\documentclass[aps,prd,reprint,twocolumn,amsmath,amssymb,superscriptaddress,nofootinbib]{revtex4-2}

\usepackage{graphicx}
\usepackage{bm}
\usepackage[colorlinks=true,allcolors=blue]{hyperref}

\begin{document}

\title{Taming noise in lattice gauge theory with just a few Schwinger--Dyson control variates}

\author{Nan Wang}
\affiliation{State Key Laboratory of Nuclear Physics and Technology, Institute of Quantum Matter, South China Normal University, Guangzhou 510006, China}
\affiliation{South China Center for Particle and Nuclear Physics, South China Normal University, Guangzhou 510006, China}
\affiliation{Key Laboratory of Atomic and Subatomic Structure and Quantum Control (MOE), Guangdong-Hong Kong Joint Laboratory of Quantum Matter, Guangzhou 510006, China}
\affiliation{Guangdong Basic Research Center of Excellence for Structure and Fundamental Interactions of Matter, Guangdong Provincial Key Laboratory of Nuclear Science, Guangzhou 510006, China}

\author{Long-cheng Gui}
\email{guilongcheng@hunnu.edu.cn}
\affiliation{Department of Physics, Hunan Normal University,  Changsha 410081, China }
\affiliation{Synergetic Innovation
Center for Quantum Effects and Applications (SICQEA), Changsha 410081, China}
\affiliation{Key Laboratory of Low-Dimensional Quantum Structures and Quantum Control of Ministry of Education, Changsha 410081, China}

\author{Jian Liang}
\email{jianliang@scnu.edu.cn}
\affiliation{State Key Laboratory of Nuclear Physics and Technology, Institute of Quantum Matter, South China Normal University, Guangzhou 510006, China}
\affiliation{South China Center for Particle and Nuclear Physics, South China Normal University, Guangzhou 510006, China}
\affiliation{Guangdong Basic Research Center of Excellence for Structure and Fundamental Interactions of Matter, Guangdong Provincial Key Laboratory of Nuclear Science, Guangzhou 510006, China}

\author{Jun Shi}
\email{junshi@gdut.edu.cn}
\affiliation{School of Physics and Optoelectronic Engineering, Guangdong University of Technology, Guangzhou, Guangdong 510006, China}
\affiliation{Guangdong Provincial Key Laboratory of Sensing Physics and System Integration Applications, Guangdong University of Technology, Guangzhou, Guangdong 510006, China}

\begin{abstract}
We develop a new strategy for selecting and optimizing Schwinger--Dyson
control variates in lattice gauge theory, achieving substantial variance
reduction with only a few basis functions. Guided by the cluster
decomposition principle, we restrict the construction of the basis
functions to gauge paths within a small neighborhood of each link and
group them according to their geometric properties. This substantially
reduces the number of fit parameters and makes it independent of the
lattice volume. We further optimize the coefficients at the operator
level, allowing them to be reused for different observables. We
demonstrate the effectiveness of our method in four-dimensional pure
$\mathrm{SU}(3)$ gauge theory. On a $16^3\times32$ lattice at $\beta=6.2$,
we achieve variance reduction factors of 33--38 for scalar glueball
correlators with only six groups of basis functions and $318(21)$ for a
$6\times10$ Wilson loop with a single control variate. After accounting for
the additional computational costs, our method improves computational
efficiency by factors of approximately 30 and 317 for the two cases,
respectively. These results demonstrate the effectiveness and practical
value of our approach for a broad range of high-precision lattice
gauge theory calculations.
Extending this approach to lattice QCD with dynamical fermions along
similar lines is also promising.
\end{abstract}

\maketitle

\section{Introduction}
\label{sec:introduction}

Reducing statistical noise is a central challenge in lattice
QCD~\cite{Lepage:1989hd}. Many approaches have been proposed to
improve the signal-to-noise ratio of lattice correlators.
For example, one can exploit information from both the real and
imaginary parts of two-point functions~\cite{Wagman:2016bam,Hong:2023jgo}.
The signal-to-noise ratio can also be improved by optimizing linear
combinations of interpolating operators~\cite{Detmold:2014signal}.
Another widely used technique is all-mode averaging, which combines
many inexpensive approximate measurements with a bias correction
obtained from a smaller set of exact measurements~\cite{Blum:2012uh}.
The cluster decomposition error reduction (CDER) method truncates
sums over operator separations at a distance beyond which the remaining
terms contribute mainly noise~\cite{Liu:2018CDER}.
A similar idea underlies the blocking method~\cite{Altenkort:2022blocking}.
In pure gauge theory, multihit and multilevel algorithms exploit the
locality of the action to average over individual links with the
surrounding links held fixed~\cite{Parisi:1983hm} or over entire
sublattices with fixed boundaries~\cite{Luscher:2001up,Barca:2024fpc}.
Complex contour deformations have also demonstrated their potential to
reduce statistical noise in two-dimensional $\mathrm{SU}(N)$ gauge
theories~\cite{Detmold:2021contour}.

Control variates offer a general way to reduce Monte Carlo errors by
adding a quantity of known zero mean whose fluctuations cancel part of
the noise in the observable~\cite{Glynn:2002}. In lattice field theory,
Schwinger-Dyson (SD) identities provide a systematic way to construct
such quantities. An early implementation demonstrated substantial
variance reduction for two-point functions in two-dimensional $\phi^4$
theory using a large basis of SD identities~\cite{Bhattacharya:2023pxx}.
However, the number of candidate basis functions is proportional to the
lattice volume, and even with $L_1$ regularization, approximately 100
coefficients remained appreciable on a $50\times50$ lattice.
Neural networks were subsequently employed to parametrize control
variates in the same $\phi^4$ theory, achieving variance reduction by
factors of tens to hundreds, with particularly promising results at
strong coupling~\cite{Bedaque:2023ovz}. The computational cost of
training, however, remains substantial, especially when separate
optimizations are performed for different time separations.
A perturbatively motivated construction was also investigated in the
two-dimensional Thirring model, reducing the number of fit parameters
to two~\cite{Lawrence:2024xsi}. While an order-of-magnitude reduction
in statistical errors was achieved at weak coupling, the improvement
was limited to approximately 10\% at strong coupling.
A related construction arises when normalizing flows transport gauge
fields between ensembles
that differ by an external source. Expanding the reweighted observable
to first order in the source strength yields an SD control variate for
the linear response~\cite{Abbott:2026ylv}.
In $(3+1)$-dimensional pure $\mathrm{SU}(3)$ gauge theory, this approach
achieved a variance reduction by a factor of approximately 50 for scalar
glueball correlators. However, owing to the computational cost of applying
the flow, the reported implementation was still about five times more
expensive than generating additional gauge configurations to achieve
the same statistical precision.

In this work, we build on the SD control variate
method by incorporating the cluster
decomposition principle, which has previously been employed in the
CDER method~\cite{Liu:2018CDER}. Our approach has two main features.
First, we restrict the construction of the SD basis to gauge paths
within a small, fixed neighborhood of each link and group the resulting
basis functions according to their geometric properties, thereby
substantially reducing the size of the basis. Second, we perform the
optimization at the operator level, allowing the same set of coefficients
to be used for different temporal separations. The number of fit
parameters also remains fixed as the lattice volume increases.

We test our method on scalar glueball correlators and Wilson loops
in four-dimensional pure $\mathrm{SU}(3)$ gauge theory at two lattice
spacings and different lattice volumes. For scalar glueball correlators,
we achieve variance reduction factors of 33--38 with only six fit
parameters on the $16^3\times32$ lattice at $\beta=6.2$. For Wilson
loops, a single control variate reduces the variance of the $6\times10$
loop by factors of approximately 320--830 across the three ensembles.
Taking into account the additional computational costs, we improve
computational efficiency by factors of approximately 30 and 317 for the two observables,
respectively, on the $16^3\times32$ lattice at $\beta=6.2$ compared
with simply generating additional gauge configurations.

\section{Theoretical framework}
\label{sec:theory}

\subsection{Schwinger-Dyson control variates}
\label{sec:sd_control_variates}

The method of control variates exploits correlations between an observable
and quantities with known expectation values~\cite{Glynn:2002}.
Consider a real observable $O[U]$ and a set of real functions $B_i[U]$
of the gauge field $U$ satisfying $\langle B_i\rangle=0$. We define the
improved estimator
\begin{equation}
  \widetilde O[U] = O[U] + \sum_{i=1}^{n} c_i B_i[U].
  \label{eq:cv_estimator}
\end{equation}
Each basis function $B_i$ is referred to as a control variate.
For any fixed coefficients $c_i$, $\langle\widetilde O\rangle
=\langle O\rangle$. We can therefore choose the coefficients to cancel
as much of the fluctuation in $O$ as possible using the chosen basis functions.

Let $M$ denote the covariance matrix of the basis functions and
$\bm v$ their covariances with $O$,
\begin{equation}
  M_{ij} = \langle B_i B_j\rangle,\qquad
  v_i = \langle O B_i\rangle.
  \label{eq:cv_covariances}
\end{equation}
The variance of the improved estimator is
\begin{equation}
  \operatorname{Var}(\widetilde O)
  = \operatorname{Var}(O) + 2\bm c^{T}\bm v + \bm c^{T}M\bm c.
  \label{eq:cv_variance}
\end{equation}
For nonsingular $M$, minimizing Eq.~\eqref{eq:cv_variance} gives
\begin{align}
  \bm c_{\rm opt} &= -M^{-1}\bm v, \label{eq:cv_optimal_coefficients}\\
  \operatorname{Var}(\widetilde O_{\rm opt})
  &= \operatorname{Var}(O) - \bm v^{T}M^{-1}\bm v.
  \label{eq:cv_minimum_variance}
\end{align}
For a single control variate $B$, Eq.~\eqref{eq:cv_minimum_variance} reduces to
\begin{equation}
  \frac{\operatorname{Var}(\widetilde O_{\rm opt})}
       {\operatorname{Var}(O)} = 1-\rho_{OB}^2,
  \label{eq:cv_single_basis}
\end{equation}
where $\rho_{OB}$ is the correlation coefficient between $O$ and $B$.
The stronger the correlation, the greater the variance reduction.

The Schwinger-Dyson identities provide a systematic way to construct
control variates with exactly vanishing expectation values~\cite{Bhattacharya:2023pxx}.
We briefly derive these identities in $\mathrm{SU}(N)$ lattice gauge theory.
The expectation value of an observable $O$ is given by
\begin{equation}
  \langle O\rangle = \frac{1}{Z}\int \mathcal{D}U\, O[U] e^{-S[U]},
  \qquad Z = \int \mathcal{D}U\, e^{-S[U]},
  \label{eq:gauge_expectation}
\end{equation}
where $S[U]$ is the action and $\mathcal{D}U=\prod_\ell dU_\ell$ is the
product of Haar measures over all links. For a given link $\ell$,
let $U_\ell\in\mathrm{SU}(N)$ denote the corresponding gauge link
variable. We define the derivative of a function $f[U]$ by
\begin{equation}
  \nabla_\ell^a f[U]
  = \left.\frac{d}{d\epsilon} f[U^{(\epsilon)}]\right|_{\epsilon=0},
  \qquad U_\ell^{(\epsilon)}=e^{i\epsilon T^a}U_\ell,
  \label{eq:link_derivative}
\end{equation}
with all other links held fixed. The Hermitian generators $T^a$
($a=1,\ldots,N^2-1$) are normalized by $\operatorname{Tr}(T^aT^b)=\delta^{ab}/2$.
Invariance of the Haar measure under left multiplication implies that
for any smooth function $F_\ell^a[U]$,
\begin{equation}
  \int \mathcal{D}U\,\nabla_\ell^a
  \bigl(F_\ell^a[U]e^{-S[U]}\bigr) = 0.
  \label{eq:sd_total_derivative}
\end{equation}
This is the SD identity in its total derivative form.
For each $\ell$ and $a$, we can therefore define
\begin{equation}
  B[F_\ell^a] = \nabla_\ell^a F_\ell^a - F_\ell^a \nabla_\ell^a S.
  \label{eq:sd_control_variate}
\end{equation}
Expanding the derivative in Eq.~\eqref{eq:sd_total_derivative}, we
readily obtain $\langle B[F_\ell^a]\rangle=0$.

Each choice of $F_\ell^a$ in Eq.~\eqref{eq:sd_control_variate} supplies a
candidate basis function. The freedom in choosing $F_\ell^a$ allows for
the construction of a large number of control variates. For example,
in the two-dimensional $\phi^4$ theory studied in
Ref.~\cite{Bhattacharya:2023pxx}, even restricting the construction to
first- and third-order monomials and imposing translational invariance
leads to $2V$ candidate basis functions, where $V$ is the lattice volume.
As the basis grows, the computational cost of evaluating the basis
functions and determining the optimal coefficients increases
substantially. Moreover, with limited statistics, optimizing a large
number of coefficients can lead to overfitting. Although $L_1$
regularization was employed in Ref.~\cite{Bhattacharya:2023pxx} to
mitigate overfitting, the number of basis functions with appreciable
coefficients remained substantial even on a $50\times50$ lattice.
A natural question is whether physical considerations can guide us in
identifying a small subset of basis functions that are particularly
effective in reducing statistical fluctuations.

\subsection{Basis selection inspired by the cluster decomposition principle}
\label{sec:basis_selection}

As indicated by Eq.~\eqref{eq:cv_single_basis}, the effectiveness of a
control variate in reducing statistical fluctuations depends on its
correlation with the observable of interest. It is therefore natural to
examine the correlation between $O$ and the SD control variate
$B[F_\ell^a]$. Replacing $F_\ell^a$ in Eq.~\eqref{eq:sd_total_derivative}
with $O F_\ell^a$, we obtain\footnote{For
a matrix-valued operator $O$, the products on both sides of
Eq.~\eqref{eq:sd_observable_correlation} are understood as real Frobenius
inner products, $(A,B)_F=\operatorname{ReTr}(A^\dagger B)$.}
\begin{equation}
  \left\langle O B[F_\ell^a]\right\rangle
  = -\left\langle F_\ell^a\nabla_\ell^a O\right\rangle.
  \label{eq:sd_observable_correlation}
\end{equation}
An immediate consequence of Eq.~\eqref{eq:sd_observable_correlation} is
that if the observable $O$ does not depend on the link $U_\ell$, its
correlation with $B[F_\ell^a]$ vanishes identically. We therefore focus
on basis functions $B[F_\ell^a]$ for which the differentiated link
$U_\ell$ also appears in the observable $O$.

Even with the differentiated link $U_\ell$ specified, the function
$F_\ell^a$ can in principle depend on all other gauge fields on the
lattice, leaving considerable freedom in the construction of the basis.
To select a compact yet effective subset of basis functions, we appeal
to the cluster decomposition principle, which has previously been
applied to variance reduction in lattice
QCD~\cite{Liu:2018CDER}. In a theory with a mass gap, the
vacuum-subtracted correlation function of two gauge-invariant operators
$O_1(x)$ and $O_2(y)$ is exponentially suppressed at large Euclidean
separations~\cite{Araki:1962cluster},
\begin{equation}
  \left|\langle O_1(x)O_2(y)\rangle\right|
  \lesssim A r^{-3/2}e^{-Mr},
  \label{eq:cluster_decomposition}
\end{equation}
where $r=|x-y|$ and $M$ is the lowest mass contributing to the
correlation. With this principle in mind, consider a function of the form
\begin{equation}
  F_\ell^a = f_\ell^a Q,
  \label{eq:sd_factorized_function}
\end{equation}
where $f_\ell^a$ depends on the gauge fields in a small neighborhood
of $\ell$, and $Q$ is a real gauge-invariant operator located far from
both $\ell$ and the support of $O$. We require $f_\ell^a$ to transform
in the same way as $\nabla_\ell^a O$ under gauge transformations.
The sum $\sum_a f_\ell^a\nabla_\ell^a O$ is then gauge invariant for
both gauge-invariant and gauge-covariant operators, with the same
Frobenius inner product convention.
Applying the cluster decomposition principle to this sum and $Q$ yields
\begin{equation}
  \left\langle Q\sum_a f_\ell^a\nabla_\ell^a O\right\rangle
  \simeq \langle Q\rangle
  \left\langle\sum_a f_\ell^a\nabla_\ell^a O\right\rangle.
  \label{eq:sd_cluster_factorization}
\end{equation}
The contribution from the expectation value of $Q$ can therefore be
absorbed into the coefficient of the original basis function.
This suggests that incorporating gauge fields far from the
region of interest may offer little additional benefit for variance
reduction.

In this work, we restrict the construction of $F_\ell^a$
to gauge paths within a small, fixed neighborhood of each link $\ell$.
We further group the resulting basis functions according to their
geometric properties and assign a common coefficient to each group.
The specific grouping depends on the observable of interest.
In this way, the number of independent fit parameters is substantially
reduced and remains independent of the lattice volume.
The effectiveness of the same set of basis functions and coefficients
on larger lattices provides numerical support for our basis selection
strategy. In practice, one can strike a balance between the size of the
basis and the effectiveness of variance reduction. As demonstrated by
the numerical results below, substantial variance reduction can be
achieved with one to eight fit parameters.

\subsection{Operator-level optimization}
\label{sec:operator_optimization}

In previous studies of lattice correlation
functions~\cite{Bhattacharya:2023pxx,Bedaque:2023ovz}, the coefficients
of the control variates were optimized separately for each Euclidean
time separation. We propose to minimize the fluctuations of the
individual operators entering the correlation function, allowing the
same set of coefficients to be used at different time separations.
More generally, consider an observable of the form
\begin{equation}
  \mathcal O = \Phi(O_1,\ldots,O_n),
  \label{eq:multilinear_observable}
\end{equation}
where the operators $O_i$ may be scalars or matrices and $\Phi$
is real-valued and linear in each argument over the real numbers.
For each operator we wish to improve, we define
\begin{equation}
  \widetilde O_i = O_i + \sum_k c_{ik} B_{ik},
  \label{eq:improved_operator}
\end{equation}
where $B_{ik}$ are the SD control variates associated with $O_i$.
In what follows, we first establish the conditions under which replacing
$O_i$ with $\widetilde O_i$ in Eq.~\eqref{eq:multilinear_observable}
preserves the expectation value of $\mathcal O$. We then examine how
reducing the fluctuations of the individual operators affects the
variance of $\mathcal O$.

While a control variate is generally required to have a vanishing
expectation value, the SD control variates considered here also have
a vanishing conditional expectation value. Let $U_i$ denote the set of
links differentiated in constructing all the SD control variates
$B_{ik}$ for $O_i$, and $U_R$ all links on the lattice that are not
differentiated. In our construction, we choose the sets $U_i$ to be
mutually disjoint. The full set
of gauge links $U$ and its subset $U_{-i}$ excluding $U_i$ can then
be written as
\begin{equation}
  U=U_R\cup\bigcup_{i=1}^{n}U_i,\qquad
  U_{-i}=U_R\cup\bigcup_{j\ne i}U_j.
\end{equation}
For each SD term in $B_{ik}$, replacing $\mathcal{D}U$ in
Eq.~\eqref{eq:sd_total_derivative} with $dU_\ell$ and again invoking
the left invariance of the Haar measure, we find that the integral
vanishes with all other links held fixed. Integrating over the
remaining links in $U_i$ then gives
\begin{equation}
  \langle B_{ik}\mid U_{-i}\rangle=0.
  \label{eq:sd_conditional_zero}
\end{equation}
Consequently, for any fixed set of coefficients,
\begin{equation}
  \langle\widetilde O_i\mid U_{-i}\rangle
  = \langle O_i\mid U_{-i}\rangle \equiv \mu_i.
  \label{eq:sd_conditional_mean}
\end{equation}
In our construction, we further require each operator $O_i$ and its
improved form $\widetilde O_i$ to depend only on $U_i$ and $U_R$,
\begin{equation}
  O_i=O_i(U_i,U_R),\qquad
  \widetilde O_i=\widetilde O_i(U_i,U_R).
\end{equation}
With $U_{-i}$ held fixed, only the $i$th operator can fluctuate. Since $\Phi$
is linear in $O_i$, Eq.~\eqref{eq:sd_conditional_mean} allows us to
replace $O_i$ with $\widetilde O_i$ without changing the expectation
value of $\mathcal O$. Repeating this procedure for each operator yields
\begin{equation}
  \langle\widetilde{\mathcal O}\rangle
  \equiv \bigl\langle\Phi(\widetilde O_1,\ldots,\widetilde O_n)\bigr\rangle
  = \langle\mathcal O\rangle.
  \label{eq:multilinear_unbiased}
\end{equation}
Under these conditions, operator-level optimization thus yields an
unbiased estimator of $\langle\mathcal O\rangle$.

We determine the coefficients $c_{ik}$ by minimizing the variance of
each $\widetilde O_i$. To understand the physical meaning of this procedure,
we decompose $\widetilde O_i$ into its conditional mean and the
fluctuations around it,
\begin{equation}
  \widetilde O_i = \mu_i + \delta_i,
  \qquad \langle\delta_i\mid U_{-i}\rangle=0.
  \label{eq:operator_fluctuation}
\end{equation}
The variance of $\widetilde O_i$ can then be written as
\begin{equation}
  \left\langle |\widetilde O_i-\langle O_i\rangle |^2\right\rangle
  = \left\langle |\mu_i-\langle O_i\rangle |^2\right\rangle
  + \left\langle |\delta_i |^2\right\rangle,
  \label{eq:operator_variance_decomposition}
\end{equation}
where $|A|^2=(A,A)_F$ denotes the
squared Frobenius norm.
The first term on the right-hand side of
Eq.~\eqref{eq:operator_variance_decomposition} is independent of the
coefficients $c_{ik}$. Minimizing the variance of $\widetilde O_i$
is therefore equivalent to minimizing $\langle|\delta_i|^2\rangle$.
If the residual $\delta_i$ vanishes, the improvement amounts to exact
conditional averaging, as achieved by the single-link multihit method
in the limit of infinitely many hits~\cite{Parisi:1983hm}.

Finally, we examine how operator-level optimization can reduce the variance
of lattice correlators. Substituting Eq.~\eqref{eq:operator_fluctuation}
into $\Phi(\widetilde O_1,\ldots,\widetilde O_n)$ and using the
multilinearity of $\Phi$, we obtain
\begin{equation}
  \widetilde{\mathcal O} = \Phi(\mu_1,\ldots,\mu_n)
  + \sum_S\Phi_S,
  \label{eq:observable_decomposition}
\end{equation}
where the sum runs over all nonempty subsets $S$ of $\{1,\ldots,n\}$,
and $\Phi_S$ is obtained by replacing $\mu_i$ with $\delta_i$ for all
$i\in S$.

We further require that no term in the lattice action involve links
from different sets $U_i$. At fixed $U_R$, the sets $U_i$ are then
mutually independent. Since each $\widetilde O_i$ depends only on
$U_i$ and $U_R$, the correlations between the operators in
Eq.~\eqref{eq:observable_decomposition} are mediated solely by the
common background gauge field $U_R$. This conditional independence,
together with Eq.~\eqref{eq:sd_conditional_mean}, gives
\begin{equation}
  \langle\widetilde O_i\mid U_R\rangle
  =\langle\widetilde O_i\mid U_{-i}\rangle
  =\mu_i.
  \label{eq:background_conditional_mean}
\end{equation}
Thus, at fixed $U_R$, the local fluctuations $\delta_i$ are mutually
independent. Furthermore, Eqs.~\eqref{eq:operator_fluctuation}
and~\eqref{eq:background_conditional_mean} imply that
$\langle\delta_i\mid U_R\rangle=0$. When squaring
Eq.~\eqref{eq:observable_decomposition}, each cross term contains at
least one fluctuation $\delta_i$ that appears only once. By the
multilinearity of $\Phi$, such terms average to zero at fixed $U_R$
and hence also after averaging over $U_R$. We thus obtain
\begin{equation}
  \operatorname{Var}(\widetilde{\mathcal O}) = \operatorname{Var}\bigl[\Phi(\mu_1,\ldots,\mu_n)\bigr] + \sum_S \langle|\Phi_S|^2\rangle.
  \label{eq:observable_variance_decomposition}
\end{equation}

As in the single-operator case in Eq.~\eqref{eq:operator_variance_decomposition},
the first term on the right-hand side of
Eq.~\eqref{eq:observable_variance_decomposition} is independent of all
the coefficients $c_{ik}$. Since each of the remaining terms contains
at least one local fluctuation $\delta_i$, suppressing these fluctuations
through operator-level optimization is expected to reduce the variance
of the correlator as well. Ideally, for an $n$-point correlation function
with sufficiently separated operators, the cluster decomposition principle
suggests that reducing the variance of each operator by a factor of $\mathcal R$
reduces the variance of the correlator by approximately a factor of $\mathcal R^n$.

\section{Numerical implementation and validation}

We test the method in four-dimensional pure $\mathrm{SU}(3)$ gauge
theory with periodic boundary conditions and the Wilson action
$S=\beta\sum_p(1-v_p)$, where $U_p$ denotes the plaquette and
$v_p=\operatorname{ReTr}U_p/3$.
As shown in Table~\ref{tab:ensembles}, we consider two lattice
spacings at $\beta=5.8$ and $6.2$, with two volumes at $\beta=6.2$.
Comparing ensembles S and L allows us to test the transferability
of the optimized coefficients across different lattice volumes at
fixed $\beta$, while comparing C and L allows us to examine the
$\beta$ dependence of the variance reduction at approximately fixed
physical volume.

\begin{table}[htbp]
\caption{Gauge ensembles used in this work. The lattice spacings
are determined using the parametrization of Ref.~\cite{Necco:2001xg}
with $r_0=0.5\,\mathrm{fm}$.}
\label{tab:ensembles}
\begin{ruledtabular}
\begin{tabular}{ccccc}
Ensemble & $\beta$ & $N_s^3\times N_t$ & $a$ (fm) & $N_{\rm cfg}$\\
\hline
C & 5.8 & $16^3\times32$ & 0.1364 & 1000\\
S & 6.2 & $16^3\times32$ & 0.0677 & 1000\\
L & 6.2 & $32^3\times64$ & 0.0677 & 500
\end{tabular}
\end{ruledtabular}
\end{table}

We generate the gauge configurations using update cycles consisting of
one heat-bath sweep followed by five overrelaxation sweeps. After 1000
thermalization cycles, we save one configuration every 25 update cycles.
Statistical uncertainties are estimated using the jackknife method.
For each observable $X$, we define the variance reduction factor
$\mathcal R_X$ as the ratio of the variances of the original and
improved estimators, each averaged over all jackknife samples.
By refitting the coefficients in each jackknife sample, we reduce
the risk of mistaking spurious correlations arising from finite
statistics for genuine variance reduction.

\subsection{Scalar glueball correlators}

We use the spatial plaquette averaged over a time slice as a scalar
glueball operator,
\begin{equation}
  G(t)=\frac{1}{3N_s^3}\sum_{\bm x}\sum_{1\leq i<j\leq3}
  v_{ij}(\bm x,t).
\end{equation}
We measure $C(t)=\langle G(t_0+t)G(t_0)\rangle-\langle G\rangle^2$
at $2\leq t/a\leq10$, averaging over all time origins $t_0$.
To satisfy the conditions for unbiased estimation in
Sec.~\ref{sec:operator_optimization}, we require a minimum separation
of $2a$ for the four- and six-link paths and $3a$ when we include
eight-link paths, which can extend two time slices away from $t_0$.

Following Eq.~\eqref{eq:sd_observable_correlation}, we differentiate
only with respect to the spatial links $U_\ell$ that appear in $G(t)$.
Let $\mathcal P_\ell$ and $\mathcal T_\ell$ denote the four spatial
and two temporal plaquettes containing $U_\ell$, respectively.
In addition to these plaquettes, we construct six-link paths from
each plaquette in $\mathcal P_\ell$ by replacing each of its three
other links with a three-link staple. For each replacement, we keep
five of the six staples, excluding the one associated with the
original plaquette. This gives
$4\times3\times5=60$ six-link paths per link, counted with
multiplicity. We denote this collection by $\mathcal D_\ell$.
We further construct eight-link paths by replacing each of the five
links other than $\ell$ in a six-link path, one at a time, with a
staple, excluding paths with immediate backtracking. The resulting
collection $\mathcal E_\ell$ contains 1340 paths per link, counted
with multiplicity.
As mentioned in Sec.~\ref{sec:basis_selection}, we group gauge paths
according to their geometric properties and assign a common coefficient
to all paths within each group. For instance, all 60 six-link paths
in $\mathcal D_\ell$ are treated as a single group.

\begin{table}[htbp]
\caption{Gauge paths and scalar weights used to construct the SD
control variates $B_k(t)$ for $G(t)$. $N_{\rm path}$ is the number
of paths in each group, counted with multiplicity.}
\label{tab:gbasis}
\begin{ruledtabular}
\begin{tabular}{cccc}
$k$ & $\mathcal C$ & $N_{\rm path}$ & $h_{\mathcal C}$\\
\hline
1 & $\mathcal D_\ell$ & 60 & $1$\\
2 & $\mathcal P_\ell$ & 4  & $1$\\
3 & $\mathcal P_\ell$ & 4  & $v_{\mathcal C}$\\
4 & $\mathcal D_\ell$ & 60 & $v_{\mathcal C}$\\
5 & $\mathcal P_\ell$ & 4  & $\sum_{p\in\mathcal T_\ell}v_p$\\
6 & $\mathcal T_\ell$ & 2  & $1$\\
7 & $\mathcal E_\ell$ & 1340 & $1$\\
8 & $\mathcal E_\ell$ & 1340 & $v_{\mathcal C}$
\end{tabular}
\end{ruledtabular}
\end{table}

For any closed gauge path
$\mathcal C\in\mathcal P_\ell\cup\mathcal T_\ell\cup\mathcal D_\ell
\cup\mathcal E_\ell$,
let $U_{\mathcal C}$ denote
the ordered product of link matrices along $\mathcal C$ and define
\begin{equation}
  v_{\mathcal C}=\frac{1}{3}\operatorname{ReTr}U_{\mathcal C}.
\end{equation}
A natural choice in Eq.~\eqref{eq:sd_control_variate} is
$F_\ell^a=\nabla_\ell^a v_{\mathcal C}$. To enlarge the basis
without extending the range of the gauge paths, we also consider
higher powers and products of the path traces. For instance,
differentiating $v_{\mathcal C}^2/2$ gives
$v_{\mathcal C}\nabla_\ell^a v_{\mathcal C}$. In this work, we
choose $F_\ell^a=h_{\mathcal C}\nabla_\ell^a v_{\mathcal C}$,
where the scalar weight $h_{\mathcal C}$ is either unity or a
linear combination of normalized traces of closed gauge paths
containing $\ell$.
For each basis function, we use the same functional form of
$h_{\mathcal C}$ for all paths within a given group.
Summing the resulting SD terms over generators, paths, and links gives
\begin{equation}
  B_k(t)=\frac{1}{3N_s^3}\sum_\ell\sum_{\mathcal C}\sum_{a=1}^{8}
  B[h_{\mathcal C}\nabla_\ell^a v_{\mathcal C}].
\end{equation}
The index $k$ labels the different constructions of the SD control
variates, as specified in Table~\ref{tab:gbasis}. The SD
derivative acts on both $h_{\mathcal C}$ and
$\nabla_\ell^a v_{\mathcal C}$. The basis functions constructed above
satisfy the requirements of Sec.~\ref{sec:theory}.

\begin{figure}[htbp]
  \centering
  \includegraphics[width=\columnwidth]{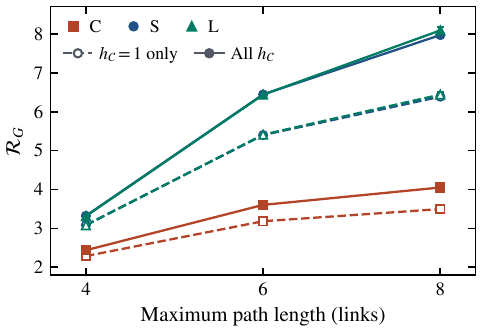}
  \caption{Variance reduction factor $\mathcal R_G$ for the scalar glueball
  operator as a function of the maximum path length. Each basis
  includes all shorter paths in Table~\ref{tab:gbasis}. Open symbols
  show the results with unit weights alone. Filled symbols show the
  results including the additional control variates with field-dependent
  weights.}
  \label{fig:basis}
\end{figure}

We now discuss the choice of basis functions. As shown in
Fig.~\ref{fig:basis}, at the operator level, $\mathcal R_G$ increases with
the maximum path length on all three ensembles for either choice
of weights. However, adding eight-link paths yields a smaller gain
than adding six-link paths. This diminishing gain is consistent with
the expectation from cluster decomposition discussed in
Sec.~\ref{sec:basis_selection}. At a fixed maximum path length,
including field-dependent weights further increases $\mathcal R_G$ by
approximately $7\%$--$26\%$ across the three ensembles.
These gains, however, come at a computational cost.
As shown in Table~\ref{tab:gbasis_cost},
the measurement cost, estimated in floating-point operations (FLOPs),
increases dramatically when eight-link paths are included.
Given the rapidly increasing computational cost and the diminishing
gain in variance reduction, we do not consider paths longer than
eight links.

\begin{table}[htbp]
\caption{Relative computational costs of measuring $G$ and the
control variates for each combination of basis groups shown in
Fig.~\ref{fig:basis}. The costs are estimated in FLOPs and normalized
to the cost of the four-link basis with $h_{\mathcal C}=1$.}
\label{tab:gbasis_cost}
\begin{ruledtabular}
\begin{tabular}{cccc}
Maximum path length (links) & 4 & 6 & 8\\
\hline
$h_{\mathcal C}=1$ only & 1.00 & 2.26 & 239\\
All $h_{\mathcal C}$ & 1.00 & 10.57 & 247
\end{tabular}
\end{ruledtabular}
\end{table}

\begin{figure}[htbp]
  \centering
  \includegraphics[width=\columnwidth]{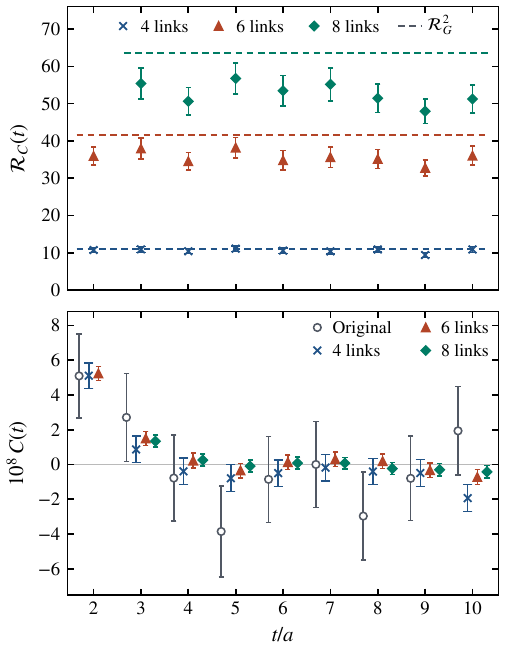}
  \caption{Variance reduction factors $\mathcal R_C(t)$ (upper panel)
  and the original and improved scalar glueball correlators $C(t)$
  (lower panel) on ensemble S. The labels indicate the maximum path
  length, with all corresponding basis functions in Table~\ref{tab:gbasis}
  included. Points in the lower panel are shifted horizontally for
  clarity.}
  \label{fig:glue}
\end{figure}

We next examine whether a finer grouping of gauge paths can further
reduce the variance of $G$. Starting with $B_1,\ldots,B_6$ in
Table~\ref{tab:gbasis}, we subdivide the six-link paths in $B_1$ and
$B_4$ according to the position of the replaced link relative to
$\ell$ and the direction of the staple displacement. Increasing the
number of independent coefficients from 6 to 16 raises $\mathcal R_G$ by
only $0.6\%$--$1.3\%$ across the three ensembles. For all groupings
tested, applying the coefficients determined on S directly to L
yields values of $\mathcal R_G$ within $0.1\%$ of those obtained by fitting
independently on L. These results support our grouping strategy,
demonstrate the transferability of the optimized coefficients across
lattice volumes, and are again consistent with the cluster
decomposition principle.

We now turn to the variance reduction of the scalar glueball
correlator. As shown in the upper panel of Fig.~\ref{fig:glue}, on
ensemble S, the variance reduction factor $\mathcal R_C(t)$ is
approximately independent of the temporal separation. With maximum
path lengths of four, six, and eight links, $\mathcal R_C(t)$ ranges
from 9 to 11, 33 to 38, and 48 to 57, respectively. These results
are close to but slightly lower than the corresponding values of
$\mathcal R_G^2$, indicated by the dashed lines, in accordance with the
expectation from cluster decomposition. The lower panel of
Fig.~\ref{fig:glue} illustrates the resulting improvement in the
precision of the correlator. Similar behavior is observed on
ensembles C and L.

To assess the computational efficiency of our method, we compare
the additional measurement cost with that of generating gauge
configurations. On ensemble S, the matrix operations alone in the
25 update cycles between successive configurations require
approximately 251~GFLOPs. In comparison, the measurement costs for
maximum path lengths of four, six, and eight links are approximately
2.8, 29, and 682~GFLOPs per configuration, respectively. Taking these
costs into account, the six-link basis achieves the highest
computational efficiency, with a gain of approximately a factor of 30
compared with simply increasing the number of gauge configurations.

\subsection{Wilson loops}

We measure rectangular Wilson loops $W(R,T)$ with $R/a=2,3,4,6$
and $T/a=2,\ldots,10$. We average the normalized real trace of
each loop over all origins and the three spatial orientations.
Here, as in the glueball case, instead of optimizing each loop
separately, we optimize the gauge links and use the same coefficients
for all loop sizes.

In the present case, each set $U_i$ contains only the single link
to be improved. As required in Sec.~\ref{sec:operator_optimization},
no term in the action may couple different sets $U_i$. Therefore,
for the Wilson gauge action, at most one link in each plaquette
can be improved. For $R\geq 2a$, all $2T/a$ temporal links of the
loop satisfy this condition. We thus improve these links and leave
the spatial links unchanged.

As in the glueball case, a natural choice for constructing the SD
control variates is $F_{\ell,1}^a=\nabla_\ell^a U_\ell$. To incorporate
information about the surrounding gauge field, we consider the six
plaquettes containing $U_\ell$ and define $L_\ell=\sum_{p\ni\ell}v_p$.
We then consider the derivative of $L_\ell^n U_\ell$ for $n\geq 1$,
\begin{equation}
 \nabla_\ell^a(L_\ell^n U_\ell)
 = nL_\ell^{n-1}(\nabla_\ell^a L_\ell)U_\ell
 + L_\ell^n\nabla_\ell^a U_\ell.
\end{equation}
We use the two terms on the right-hand side to construct separate
control variates, allowing their coefficients to be optimized
independently. Including powers of $L_\ell$ up to $n=3$, we obtain
seven SD control variates $B_k=\sum_a B[F_{\ell,k}^a]$, with
\begin{align}
 F_{\ell,2j+1}^a &= L_\ell^j \nabla_\ell^a U_\ell,
 & j&=0,\ldots,3,\\
 F_{\ell,2j+2}^a &= L_\ell^j(\nabla_\ell^a L_\ell)U_\ell,
 & j&=0,\ldots,2.
\end{align}
In the numerical implementation, we replace $L_\ell$ by $L_\ell-3.6$
to improve the numerical conditioning of the fit without changing
the space spanned by the basis functions.
Each $B_k$ transforms in the same way as $U_\ell$ under gauge
transformations. We evaluate all $B_k$ on the original gauge field
and use $\widetilde U_\ell=U_\ell+\sum_{k=1}^K c_k B_k$.
For a backward step, we use $\widetilde U_\ell^\dagger$.

Since gauge invariance implies $\langle U_\ell\rangle=0$, we
determine the coefficients by minimizing
$\langle|\widetilde U_\ell|^2\rangle$ over all temporal links.
For each basis size $K=1,\ldots,7$, we fit the coefficients
independently on C and S and repeat the fit in each jackknife
sample. On ensemble L, refitting the coefficients and recomputing
the improved Wilson loops in each jackknife sample would be
computationally expensive. We therefore use the coefficients
determined on ensemble S.

\begin{figure}[htbp]
  \centering
  \includegraphics[width=\columnwidth]{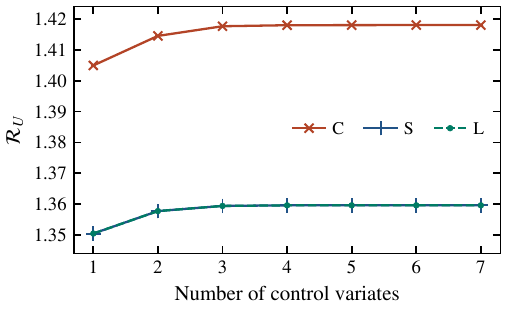}
  \caption{Variance reduction factor $\mathcal R_U$ for a single temporal
  link using $B_1,\ldots,B_K$.}
  \label{fig:link_basis}
\end{figure}

As shown in Fig.~\ref{fig:link_basis}, a single control variate
$B_1$ already increases $\mathcal R_U$ by approximately $30\%$--$40\%$.
Including the second control variate further increases $\mathcal R_U$ by
less than $1\%$ on all three ensembles, while the remaining
control variates have negligible effects. The nearly identical
values of $\mathcal R_U$ on S and L support the use of the coefficients
determined on S for the larger lattice L.

In fact, when only $B_1$ is used, both the optimal coefficient
$c_1$ and the corresponding variance reduction factor $\mathcal R_U$ can be obtained
analytically. With $C_F=4/3$, Eq.~\eqref{eq:sd_control_variate} gives
\begin{equation}
 B_1=-C_F U_\ell+
 \beta\sum_a(\nabla_\ell^a L_\ell)\nabla_\ell^a U_\ell.
\end{equation}
The second term is orthogonal to $U_\ell$ in the real Frobenius
inner product. Applying the SD identity to $\nabla_\ell^a L_\ell$
and summing over $a$ gives
$\beta\langle\sum_a(\nabla_\ell^a L_\ell)^2\rangle
=C_F\langle L_\ell\rangle$. Using
$(\nabla_\ell^a U_\ell,\nabla_\ell^b U_\ell)_F=\delta^{ab}/2$
in Eqs.~\eqref{eq:cv_optimal_coefficients} and~\eqref{eq:cv_minimum_variance},
we obtain
\begin{equation}
  c_1=\frac{1}{C_F+\beta\langle P_t\rangle},
  \qquad \mathcal R_U=1+\frac{C_F}{\beta\langle P_t\rangle},
  \label{eq:single_link_coeff}
\end{equation}
where $\langle P_t\rangle=\langle L_\ell\rangle/6$ is the average
temporal plaquette. Substituting the corresponding values of $\beta$
and the average temporal plaquette into Eq.~\eqref{eq:single_link_coeff},
we find that the analytical results for both $c_1$ and $\mathcal R_U$ are in
excellent agreement with those obtained from numerical optimization
on ensembles C and S. The analytical results on L are nearly identical
to those on S, further supporting the transferability of the optimized
coefficients.

\begin{figure}[htbp]
  \centering
  \includegraphics[width=\columnwidth]{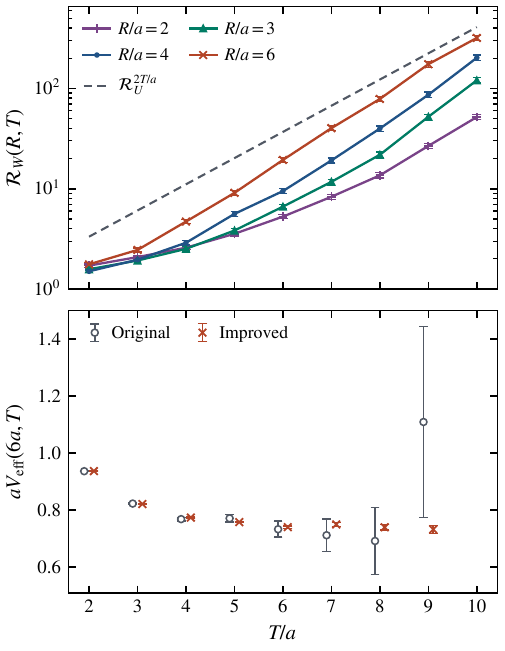}
  \caption{Variance reduction factors $\mathcal R_W(R,T)$ for
  Wilson loops on ensemble S using $B_1$ alone (upper panel) and
  the effective potential at $R=6a$ from the original and improved
  loops (lower panel). Points in the lower panel are shifted
  horizontally for clarity.}
  \label{fig:loops}
\end{figure}

The modest reduction in the variance of a single link translates
into a much larger gain for Wilson loops as the temporal extent
increases. The upper panel of Fig.~\ref{fig:loops} shows the
results on S with $B_1$ alone. At $R=6a$, $\mathcal R_W(R,T)$
grows from $1.76(6)$ at $T=2a$ to $318(21)$ at $T=10a$.
For an individual Wilson loop at a fixed origin and orientation,
the squared expectation value is exponentially suppressed for
sufficiently large loops, so that
\begin{equation}
  \operatorname{Var}(W)=\langle W^2\rangle-\langle W\rangle^2
  \simeq\langle W^2\rangle.
\end{equation}
In this limit, if the variance reduction factors of individual links
accumulate multiplicatively, improving all $2T/a$ temporal links
gives a variance reduction factor of $\mathcal R_U^{2T/a}$, indicated by the
dashed line. As shown in Fig.~\ref{fig:loops},
the observed variance reduction approaches this ideal value as $R$
and $T$ increase. In fact, before averaging over origins and
orientations, the variance reduction factor for the $6\times10$
loop on S is 406, remarkably close to the ideal value of 407.
Results for different numbers of control variates on all three
ensembles are summarized in Table~\ref{tab:wgains}.

\begin{table}[htbp]
\caption{Variance reduction factors $\mathcal R_W(6a,10a)$
for the first $K$ control variates. On L, the coefficients are
taken from S.}
\label{tab:wgains}
\begin{ruledtabular}
\begin{tabular}{cccc}
Ensemble & $K=1$ & $K=3$ & $K=7$\\
\hline
C & $831(57)$ & $991(68)$ & $993(68)$\\
S & $318(21)$ & $357(23)$ & $358(23)$\\
L & $325(28)$ & $365(32)$ & $366(32)$
\end{tabular}
\end{ruledtabular}
\end{table}

The lower panel of Fig.~\ref{fig:loops} shows the effect on the
precision of the effective potential,
\begin{equation}
  aV_{\rm eff}(R,T)=\ln\frac{\langle W(R,T)\rangle}
                                {\langle W(R,T+a)\rangle}.
\end{equation}
At $R=6a$, the statistical errors of the original results grow
rapidly with increasing $T$, whereas the improved results exhibit
a clear plateau even at large temporal separations. At $T=9a$,
for instance, the statistical error on $aV_{\rm eff}$ decreases
from $0.335$ to $0.014$, a reduction by a factor of about 24.

As in the glueball case, we assess the computational efficiency of
our method. A key advantage of operator-level optimization is that
the improved temporal links can be reused for all 36 loop sizes.
On ensemble S, measuring the original Wilson loops costs approximately
6.84~GFLOPs per configuration. Improving all temporal links with
$B_1$ alone adds only 0.52~GFLOPs, corresponding to approximately
$0.2\%$ of the combined cost of configuration generation and measurement.
Consequently, for the $6\times10$ Wilson loop, the variance reduction
factor of $318(21)$ translates into an efficiency gain of approximately
a factor of 317 compared with simply generating additional gauge
configurations.

\section{Summary and outlook}

We have developed a new strategy for selecting Schwinger--Dyson
control variates based on the cluster decomposition principle,
which substantially reduces the basis size while retaining the
effectiveness of variance reduction. For scalar glueball correlators,
we achieve variance reduction factors of 33--38 with only six groups
of basis functions. For Wilson loops, a single control variate
reduces the variance of the $6\times10$ loop by a factor of $318(21)$.
Taking into account the additional computational costs, our method
improves computational efficiency by factors of approximately 30
and 317, respectively, on ensemble S compared with simply generating
additional gauge configurations. These results demonstrate the
considerable potential of our method for practical lattice gauge
theory calculations.

In future work, we plan to extend our method to smeared operators
and apply it to more challenging problems in pure gauge theory,
including the calculation of glueball matrix elements, glueball
scattering amplitudes, and higher-order coefficients in the $\theta$
expansion of the vacuum energy. A further goal is to extend our
approach to lattice QCD with dynamical fermions, where a key
challenge is to efficiently evaluate the contribution of the
fermion determinant to the SD identities.

\begin{acknowledgments}
We thank Keh-Fei Liu for useful discussions.
This work is supported by the National Natural Science Foundation
of China under Grants No.~12575085, No.~12635009, No.~12675103 and No.~12647103.
Numerical calculations were performed on the Xiangjiang-1 cluster
at Hunan Normal University in Changsha and the Southern Nuclear
Science Computing Center (SNSC).
\end{acknowledgments}

\bibliography{references}

\end{document}